\documentclass[letterpaper,journal]{IEEEtran}
\usepackage{newtxtext,newtxmath}
\usepackage{amsmath,amsfonts}
\usepackage{algorithmic}
\usepackage{algorithm}
\usepackage{array}
\usepackage{booktabs}
\usepackage[caption=false,font=normalsize,labelfont=sf,textfont=sf]{subfig}
\usepackage{textcomp}
\usepackage{stfloats}
\usepackage{balance}
\usepackage{url}
\usepackage{verbatim}
\usepackage{graphicx}
\usepackage{cite}
\usepackage{placeins}
\usepackage{tabularx, array}
\usepackage{amsfonts}
\usepackage[table]{xcolor}
\usepackage{pgfplots,pgfplotstable}
\pgfplotsset{compat=1.18}
\begin{document}

\title{Which Building Geometry Matters? Multiband Outdoor-to-Indoor Channel Characterization and Geometry-Coupled Modeling from 2.9 to 15 GHz}

\author{
Enrui~Liu,~\IEEEmembership{Student~Member,~IEEE,}
Pan~Tang,~\IEEEmembership{Member,~IEEE,}
Jianhua~Zhang,~\IEEEmembership{Fellow,~IEEE,}
Haiyang~Miao,\\
Qi~Zhen,
Xiaofan~Zou,
and~Zetao~Deng%

\thanks{
Enrui Liu, Pan Tang, Jianhua Zhang, Qi Zhen, Xiaofan Zou, and
Zetao Deng are with
Beijing University of Posts and Telecommunications,
Beijing 100876, China.
}%
\thanks{
Haiyang Miao is with
Tsinghua University,
Beijing 100084, China.
}%
}

\markboth{IEEE Transactions on Antennas and Propagation}%
{Liu \MakeLowercase{\textit{et al.}}:
Multiband O2I Propagation Characterization
and Geometry-Aware Path Loss Modeling}


\maketitle

\begin{abstract}
Balancing wider contiguous bandwidth with longer propagation range, the upper
mid-band is a promising candidate for sixth-generation (6G) networks. Co-siting
it on existing fifth-generation (5G) macro sites lowers deployment costs, yet
assessing reuse feasibility for indoor users requires quantifying
outdoor-to-indoor (O2I) propagation loss, particularly for the power-limited
uplink. We measured O2I path loss at 226 indoor positions across eight
frequencies (2.9--15~GHz). Under a 10-Mb/s uplink budget, 90\% coverage
requires an extra 5.89--8.89~dB at 6.1--10~GHz and 10.78~dB at 15~GHz; at
8~GHz, coverage reaches 94.9\% along a straight corridor versus 35.9\% in
turning corridors and stairwells. Because conventional O2I models cannot fully
capture such layout-driven spatial variations, we screen 40 geometric
descriptors using the Shapley population variable importance measure (SPVIM) on
ray-tracing data from 36 synthetic buildings, identifying five dominant
descriptors of structural obstruction and window accessibility. Based on these
descriptors, we propose a geometry-coupled O2I (GC-O2I) model. Over 30 spatial
splits of 177 measured positions, GC-O2I achieves a mean test root-mean-square
error (RMSE) of 8.29~dB---26.1\% below calibrated 3GPP O2I and 0.61~dB below
both calibrated multiwall O2I benchmarks---with its clearest gains under
complex obstruction in deep third-floor and post-turn corridors.
\end{abstract}


\section{Introduction}
\label{sec:introduction}

The growing demand for mobile broadband services and the
limited availability of contiguous spectrum below 6~GHz
have motivated the exploration of the upper mid-band
spectrum for sixth-generation (6G) wireless communications.
Offering a favorable balance between available bandwidth
and propagation range, this spectrum is particularly
attractive for wide-area capacity enhancement
\cite{zhang2025midband,tang2025fr3,miao2025ojcoms,
zhang2026procieee}. Deploying upper mid-band carriers
at existing fifth-generation (5G) macro sites offers
a cost-effective approach to network evolution by
reducing the need for additional infrastructure.
The feasibility of this strategy largely depends on
the coverage that can be maintained under the existing
site distribution.

A substantial share of mobile traffic demand originates
from indoor environments, where users frequently rely
on outdoor macro base stations for cellular connectivity.
Consequently, the capacity benefits of upper mid-band
deployment depend critically on whether the additional
spectrum can reach these indoor users. Even with
comparable outdoor coverage, higher-frequency carriers
may experience substantially different building
penetration and indoor propagation losses
\cite{miao2023multiband}. This challenge is particularly
pronounced for uplink transmissions, where the limited
transmit power of mobile terminals restricts the
available link margin. Understanding outdoor-to-indoor
(O2I) propagation across frequencies is therefore
essential for assessing macro-site reuse and identifying
where supplementary indoor coverage is required.

Extensive measurement campaigns have investigated
the propagation characteristics of O2I channels.
Kristem \emph{et al.} characterized the three-dimensional
angular properties of O2I channels in urban macrocell
and microcell environments, including the influence
of indoor receiver height~\cite{kristem2017}.
Bas \emph{et al.} investigated the effects of incidence
angle and outdoor scattering on indoor reception
at 28~GHz~\cite{bas2019}.
From a multiband perspective, Miao \emph{et al.}
examined propagation characteristics at 3.3, 6.5,
15, and 28~GHz and their implications for wireless
system performance~\cite{miao2023multiband}.
Recent studies have further characterized upper
mid-band multiple-input multiple-output (MIMO)
channels~\cite{miao2024sixghz,miao2025jsac}
and channel hardening in urban macrocell
environments~\cite{tang2026awpl}.
Liu \emph{et al.} experimentally characterized
the penetration losses of common building materials
over 4--16~GHz, revealing distinct frequency
dependencies among different materials
\cite{liu2024penetration}.
At the coverage level, Shakya \emph{et al.}
evaluated dense urban O2I propagation across
3.5--28~GHz~\cite{shakya2022}.
These investigations provide valuable insight into
the frequency dependence of building penetration,
multipath propagation, and indoor coverage.

Alongside channel characterization, various path
loss (PL) models have been developed for O2I
propagation prediction. The Third Generation
Partnership Project (3GPP) TR~38.901 O2I model
combines outdoor PL, external-wall penetration loss,
and indoor-depth-dependent attenuation
\cite{3gpp38901}. Recommendation ITU-R P.2109
statistically characterizes building entry loss
as a function of frequency, building class, and
elevation angle~\cite{iturp2109}.
Based on measurements spanning 0.8--28~GHz,
Rodriguez \emph{et al.} developed an empirical
O2I PL model incorporating frequency-dependent
building penetration and internal multiwall
attenuation~\cite{rodriguez2017o2i}.

To improve site-specific prediction accuracy,
explicit building geometry has been incorporated
into propagation modeling.
Inomata \emph{et al.} developed a corridor PL
model accounting for carrier frequency and
three-dimensional incidence angle~\cite{inomata2017}.
Kim \emph{et al.} proposed a semi-deterministic
O2I model incorporating building-perimeter effects,
outdoor blockage, and indoor structural information
\cite{kim2026}.
More detailed geometric representations have been
exploited through ray tracing (RT) for O2I multipath
prediction at 4 and 14~GHz~\cite{koivumaki2023}.
Data-driven approaches, including RadioUNet
\cite{levie2021} and IRGAN~\cite{cisse2023},
have also demonstrated the potential of building
layout information for radio-map prediction.

Despite these advances, two issues remain particularly
relevant to upper mid-band O2I coverage prediction.
First, both the coverage penalty at higher frequencies
and the severe spatial disparities across different
zones within the same building remain insufficiently
quantified. Aggregate PL statistics obscure how much
additional link margin is required to sustain indoor
coverage and how sharply coverage diverges between
straight glass-entry corridors and obstructed interior
regions at the same frequency.
Second, it remains unclear which building geometric
characteristics actually govern these layout-driven
spatial variations and can be translated into an
accurate low-complexity model. Because facade entry,
material traversal, and interior partitions co-vary
within a single building, a systematic cross-building
assessment is needed to isolate a compact set of
informative geometric descriptors and verify that they
genuinely improve within-building spatial prediction.
To address these issues, this paper first quantifies
multiband O2I coverage degradation and same-frequency
spatial disparities against the standard 3GPP model.
It then identifies key cross-building geometric
descriptors via SPVIM, formulates the geometry-coupled
O2I (GC-O2I) model, and verifies its spatial prediction
gains over calibrated benchmarks. The main contributions
are summarized as follows.

\begin{itemize}

\item \textbf{Multiband O2I propagation characterization
and coverage assessment.}
We conduct wideband O2I channel measurements at eight
frequencies from 2.9 to 15~GHz across 226 common indoor
positions. Through paired-location analysis, we
characterize the frequency evolution of path loss
from facade entry to interior
propagation, and evaluate uplink coverage
and additional link-margin requirements across
different indoor zones.

\item \textbf{Cross-building identification of geometric
descriptors.}
We establish a systematic geometric screening framework
based on the Shapley population variable importance
measure (SPVIM)~\cite{williamson2020spvim} using
ray-tracing simulations across diverse synthetic
building layouts. Accounting for multi-feature interactions
and cross-building predictive generalization, this framework
robustly isolates five dominant descriptors governed by
indoor structural obstruction and clear-window
accessibility, and verifies their out-of-sample predictive
utility on unseen layouts.

\item \textbf{Geometry-coupled path-loss modeling and
spatial validation.}
We formulate the four-parameter GC-O2I model using four
non-redundant geometric inputs that combine a saturating
obstruction loss with a window-accessibility loss
governed by the clear-window area fraction. Using
held-out positions across eight frequencies, we decompose
total error into band-offset and within-band spatial
components, evaluate location-wise gains under complex
obstruction, and quantify each component's contribution
through ablation analysis.

\end{itemize}

{\widowpenalty=10000
The remainder of this paper is organized as follows.
Section~\ref{sec:measurement} describes the measurement
campaign. Section~\ref{sec:tap_measured_o2i}
characterizes multiband O2I propagation.
Section~\ref{sec:factor_screening} presents the
geometric descriptor identification framework.
Section~\ref{sec:coverage_model} develops and evaluates
the GC-O2I model at held-out measurement positions.
Finally, Section~\ref{sec:conclusion} concludes the paper.\par}

\section{Channel Measurement Platform and Environment}\label{sec:measurement}
\subsection{Measurement Platform}

Fig.~\ref{fig:platform} shows the wideband single-input
single-output (SISO) channel sounder used at eight carrier
frequencies from 2.9 to 15~GHz. At the transmitter (Tx),
a power amplifier (PA) amplifies a 511-symbol pseudonoise
(PN9) sequence from the signal generator and drives a
band-matched directional horn antenna.
At the receiver (Rx), a band-matched omnidirectional antenna feeds a
10-dB attenuator and a low-noise amplifier (LNA) ahead of
the spectrum analyzer. Fifty snapshots were recorded at each
position and frequency. With three samples per symbol,
each acquisition spans ten PN9 periods, yielding
$3\times511\times10=15\,330$ samples.
Table~\ref{Table.1} summarizes the sounder settings.

\begin{table}[!ht]
\centering
\caption{Measurement System Parameters}
\label{Table.1}
\footnotesize
\renewcommand{\arraystretch}{1.08}
\begin{tabular*}{\columnwidth}{@{\extracolsep{\fill}}ll@{}}
\toprule
\textbf{Parameter} & \textbf{Setting}\\
\midrule
Carrier frequencies (GHz) & 2.9, 3.9, 4.6, 4.9, 6.1, 8, 10, 15\\
Measurement bandwidth & 480~MHz\\
Tx power / Rx attenuation & 10~dBm / 10~dB\\
Tx / Rx antennas & Band-matched horn / omnidirectional\\
Combined antenna gain & 15.2--23.5~dBi (band-specific)\\
Symbol rate / sampling rate & 200~Msymbols/s / 600~MSa/s\\
Sounding sequence & PN9, 511 symbols per period\\
Samples per symbol / period & 3 / 1533\\
Acquisition length & 10 periods (15\,330 samples)\\
Snapshots per position per band & 50\\
\bottomrule
\end{tabular*}
\end{table}

\subsection{Measurement Environment}

\begin{figure*}[!t]
\centering
\begin{minipage}[t]{\columnwidth}
\centering
\includegraphics[width=\linewidth]{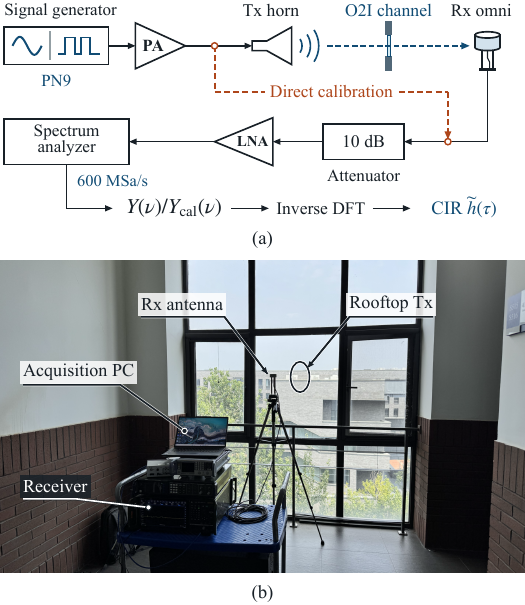}
\caption{Wideband SISO sounder. (a) Operating principle of the measurement platform. (b) Photograph of the experimental measurement platform.}
\label{fig:platform}
\end{minipage}\hfill%
\begin{minipage}[t]{\columnwidth}
\centering
\includegraphics[width=\linewidth]{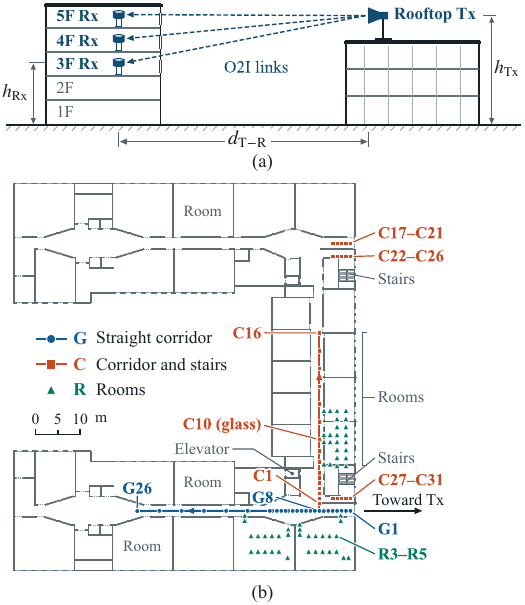}
\caption{(a) Schematic of the measurement scenario. (b) Fifth-floor measurement route map.}
\label{fig:measurement_setup}
\end{minipage}
\end{figure*}

The Tx was installed on the roof of the teaching and
experimental complex at the Shahe Campus of Beijing
University of Posts and Telecommunications at height
$h_{\mathrm{Tx}}=27.8$~m.
Fig.~\ref{fig:measurement_setup}(a) shows the antenna
heights $h_{\mathrm{Tx}}$ and $h_{\mathrm{Rx}}$ and the horizontal
separation $d_{\mathrm{T-R}}$ for reception on floors~3--5 of the
adjacent building, where the Rx heights are
$h_{\mathrm{Rx}}=12.7$, $18.1$, and $23.5$~m on floors~3, 4, and~5,
respectively (5.4-m floor spacing). The Tx stands approximately
50.0~m horizontally from the illuminated east facade, yielding
horizontal separations $d_{\mathrm{T-R}}$ of 50.7--98.9~m
(3-D Tx--Rx distances of 51.2--100.1~m) and depression angles
of $8.7^\circ$--$16.5^\circ$ (3F), $5.7^\circ$--$10.8^\circ$ (4F),
and $2.5^\circ$--$4.8^\circ$ (5F). In total, 227 positions were surveyed.
Each floor included 26 positions along the straight
corridor~G and 31 along the adjoining corridor and
stairwells~C. The fifth floor also included 56 positions
in rooms (R). As shown in Fig.~\ref{fig:measurement_setup}(b),
the two corridor profiles share G1--G8. One continues
straight to G26, while the other turns at G8 and follows
C1--C16.
The Tx and Rx locations were held fixed across bands so that
frequency comparisons refer to the same physical links.

\subsection{Measurement Data Post-Processing}

The measured in-phase and quadrature (I/Q) signal includes
the radio-frequency (RF) chain and antenna responses.
For a transmitted sequence $x(\tau)$ and channel impulse
response (CIR) $h(\tau)$, the received signal is
\begin{equation}
y(\tau) = x(\tau)*h_{\mathrm{Tx}}(\tau)*a_{\mathrm{Tx}}(\tau)*h(\tau)*a_{\mathrm{Rx}}(\tau)*h_{\mathrm{Rx}}(\tau),
\end{equation}
where $*$ denotes convolution in delay $\tau$.
The responses of the Tx and Rx RF chains are
$h_{\mathrm{Tx}}$ and $h_{\mathrm{Rx}}$, and those of
the antennas are $a_{\mathrm{Tx}}$ and $a_{\mathrm{Rx}}$.
Before sounding, we connected the RF chains directly,
bypassing both antennas as in Fig.~\ref{fig:platform}(a),
to record
\begin{equation}
y_{\mathrm{cal}}(\tau) = x(\tau)*h_{\mathrm{Tx}}(\tau)*h_{\mathrm{Rx}}(\tau).
\end{equation}
Taking the inverse Fourier transform of the ratio of
the measured spectrum $Y(\nu)$ to the calibration spectrum
$Y_{\mathrm{cal}}(\nu)$ gives
\begin{equation}
\widetilde h(\tau) = \mathcal{F}^{-1}\!\left\{\frac{Y(\nu)}{Y_{\mathrm{cal}}(\nu)}\right\} = a_{\mathrm{Tx}}(\tau)*h(\tau)*a_{\mathrm{Rx}}(\tau),
\end{equation}
where $\nu$ denotes frequency. To extract path loss at each
position and frequency, the power delay profiles (PDPs) of the
50 recorded snapshots are averaged to form a local mean PDP, and
delay bins exceeding a 6-dB threshold above the estimated noise
floor are summed after noise-power subtraction. Because the
calibrated CIR $\widetilde h(\tau)$ includes both antenna
responses in this SISO setup, the calibrated combined Tx--Rx
antenna gain is de-embedded along the direct Tx--Rx geometric
direction. Across 2.9--15~GHz, the effective maximum measurable
path loss spans approximately 129--139~dB (reaching 135~dB at
6.1~GHz, 137--138~dB at 8--10~GHz, and 139~dB at 15~GHz). Notably, the ceiling across
6.1--15~GHz remains 7--11~dB above the 128.03-dB uplink threshold
evaluated in Section~\ref{sec:tap_measured_o2i}.

\section{Multiband O2I Propagation Characteristics}
\label{sec:tap_measured_o2i}

This section characterizes outdoor-to-indoor propagation across eight carrier frequencies 
from 2.9 to 15~GHz using the 226 common indoor positions with valid path-loss measurements 
in every band, comprising 78 positions along the straight corridor~G, 92 along the adjoining 
turning corridor and stairwell~C across floors 3--5, and 56 in fifth-floor rooms~R. Transmit power is 
held constant across frequencies so that observed coverage variations reflect propagation effects alone.

\subsection{Overall Path Loss and Uplink Coverage}
\label{subsec:tap_overall}
\label{subsec:sec3_reliability}

To evaluate propagation-induced coverage scaling on a uniform link-budget basis, we adopt a reference 
urban macro uplink budget. For a target net rate $R_{\mathrm{net}}$, system bandwidth $B_{\mathrm{sys}}$ 
in Hz, scheduled resource fraction $\rho_{\mathrm{sch}}$, and control overhead $\eta_{\mathrm{OH}}$, 
the required spectral efficiency $\eta_{\mathrm{req}}$, receiver sensitivity $P_{r,\min}$, and maximum 
allowable path loss $\mathrm{MAPL}_{\mathrm{UL}}$ are given by
\begin{equation}
\begin{aligned}
\eta_{\mathrm{req}} &= \frac{R_{\mathrm{net}}}{B_{\mathrm{sys}}\rho_{\mathrm{sch}}(1-\eta_{\mathrm{OH}})},\\
P_{r,\min} &= -174 + 10\log_{10}B_{\mathrm{sys}} + \mathrm{NF} \\
&\quad + 10\log_{10}\!\left(2^{\eta_{\mathrm{req}}}-1\right) + G_{\mathrm{imp}} + M_{\mathrm{BLER}},\\
\mathrm{MAPL}_{\mathrm{UL}} &= P_t + G_t + G_r - L_{\mathrm{sys}} - P_{r,\min}.
\end{aligned}
\label{eq:sec3_mapl}
\end{equation}
For a 10-Mb/s uplink target over 20~MHz with full resource scheduling, 14\% overhead, a 5-dB noise figure, 
and 3~dB of combined implementation and block-error-rate margin, the receiver sensitivity is $-96.03$~dBm. 
Combining this sensitivity with a 23-dBm terminal, 0- and 15-dBi terminal and base-station antenna gains, 
and 6~dB of body, interference, and feeder losses yields $\mathrm{MAPL}_{\mathrm{UL}}=128.03$~dB. 

\begin{figure*}[!t]
\centering
\includegraphics[width=\textwidth]{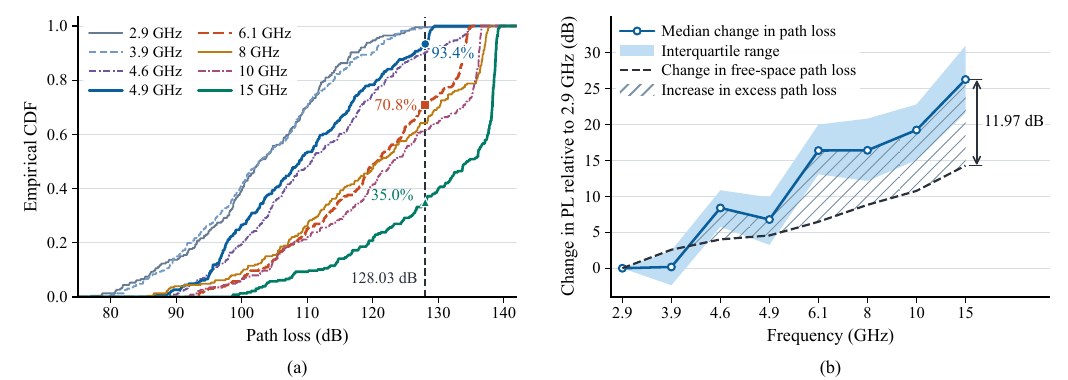}
\caption{Path loss at 226 indoor locations. (a) Empirical CDFs and the 128.03-dB uplink threshold. (b) Changes in path loss relative to 2.9~GHz, computed separately at each location. Hatching shows how much the median increase exceeds the free-space prediction.}
\label{fig:tap_raw_pl_cdf}
\end{figure*}

Fig.~\ref{fig:tap_raw_pl_cdf}(a) overlays $\mathrm{MAPL}_{\mathrm{UL}}=128.03$~dB on the empirical cumulative 
distribution functions (CDFs) of measured path loss across all eight bands. Indoor uplink coverage remains 
high below 5~GHz, ranging from 90.3\% to 99.6\% and reaching 93.4\% at 4.9~GHz. Moving into the 6.1--10-GHz 
upper mid-band reduces overall coverage to 70.8\% at 6.1~GHz, 64.2\% at 8~GHz, and 61.1\% at 10~GHz, followed 
by a steep decline to 35.0\% at 15~GHz. Directly from the 90th-percentile path loss $PL_{90}$ of each CDF, we 
quantify the additional link margin required to sustain 90\% indoor coverage as 
$\Delta M_{90}=\max(0,\,PL_{90}-\mathrm{MAPL}_{\mathrm{UL}})$. Whereas all bands below 5~GHz satisfy the 90\% target without
extra margin ($\Delta M_{90}=0$~dB), sustaining 90\% coverage
requires 5.89--8.89~dB of additional margin across 6.1--10~GHz
and 10.78~dB at 15~GHz. Because the measurement ceiling at
6.1--15~GHz (135--139~dB) lies well above $\mathrm{MAPL}_{\mathrm{UL}}$,
all reported coverage fractions are unaffected by noise-floor
censoring, whereas $PL_{90}$ and $\Delta M_{90}$ represent
conservative lower bounds where deep-indoor links approach the
dynamic-range limit.

To separate building-induced attenuation from free-space spreading, the excess path loss at 
position $i$ with three-dimensional Tx--Rx distance $d_i$ is defined as
\begin{equation}
L_{\mathrm{ex},i}(f)=PL_i(f)-20\log_{10}(4\pi f d_i/c),
\label{eq:tap_frequency_residual}
\end{equation}
where $f$ is the carrier frequency in Hz and $c$ is the speed of light. Differencing 
same-position measurements across frequencies eliminates $d_i$ directly. As shown 
in Fig.~\ref{fig:tap_raw_pl_cdf}(b), the paired median path-loss increment relative to 
2.9~GHz reaches 16.37~dB at 6.1~GHz and 26.24~dB at 15~GHz, of which 14.27~dB stems from 
free-space spreading and 11.97~dB from excess building attenuation. Fitting a shared 
frequency exponent with position-specific intercepts $a_i$,
\begin{equation}
PL_i(f)=a_i+10\gamma\log_{10}(f/f_0)+\varepsilon_i(f),
\label{eq:tap_frequency_regression}
\end{equation}
with $f_0=1$~GHz yields $\gamma=3.896$, corresponding to an average slope of 11.73~dB per 
frequency doubling.

Notably, both the overall path loss and excess attenuation behave nonmonotonically across
2.9--15~GHz rather than rising smoothly with frequency. For example, the paired median path loss
remains nearly flat between 2.9 and 3.9~GHz, decreases from 4.6 to
4.9~GHz (allowing overall coverage to rebound from 90.3\% to 93.4\%), and produces a crossover
between the 6.1- and 8-GHz CDFs in Fig.~\ref{fig:tap_raw_pl_cdf}(a). To clarify the mechanisms
behind these nonmonotonic trends and examine how exterior facade materials and subsequent indoor
structures govern multiband attenuation, the next subsection analyzes propagation separately at
facade entry and along indoor routes.

\subsection{Propagation Charactrizations}
\label{subsec:tap_entry_indoor}

\subsubsection{Exterior facade entry}
To examine how exterior building structure shapes frequency scaling and contributes to the
nonmonotonicity observed above, we compare three fifth-floor measurement groups near the
building perimeter: five glass-facing positions (G1--G5), five mixed-facade positions (C27--C31,
facing a concrete wall with an adjacent side glass window), and three purely concrete-facing
positions (R3--R5).

\begin{figure}[!t]
\centering
\includegraphics[width=\columnwidth]{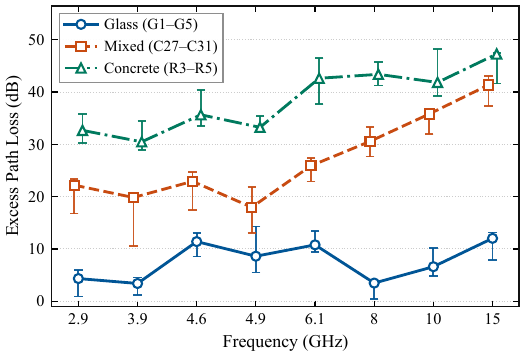}
\caption{Median excess path loss of fifth-floor measurement groups by exterior facade type from 2.9 to 15~GHz, with bars spanning the observed range.}
\label{fig:tap_facade}
\end{figure}

Fig.~\ref{fig:tap_facade} reveals sharply distinct frequency responses across the three facade types. 
Below 5~GHz, excess path loss remains relatively stable within each group, with concrete-facing 
positions already exceeding glass-facing medians by more than 28~dB at 2.9~GHz. Above 5~GHz, however, 
the trajectories diverge markedly: both concrete- and mixed-facade groups exhibit strong upward 
attenuation trends, with mixed-facade loss rising by a median of $+14.49$~dB from 4.9 to 8~GHz and 
approaching concrete-like levels by 15~GHz. In contrast, the glass-facing group fluctuates 
nonmonotonically across frequency and dips locally near 8~GHz, potentially contributing to the 6.1--8-GHz 
CDF crossover in Fig.~\ref{fig:tap_raw_pl_cdf}(a) and agreeing with prior glass penetration 
measurements~\cite{liu2024penetration}. Consequently, although all glass- and mixed-facade positions 
satisfy the uplink budget at 8~GHz, coverage diverges completely at 15~GHz, where all five glass-facing 
positions remain covered compared with only one mixed-facade position and none of the concrete-facing 
positions.

\subsubsection{Indoor corridor propagation}
\label{subsec:sec3_route}
\begin{figure*}[!t]
\centering
\includegraphics[width=\textwidth]{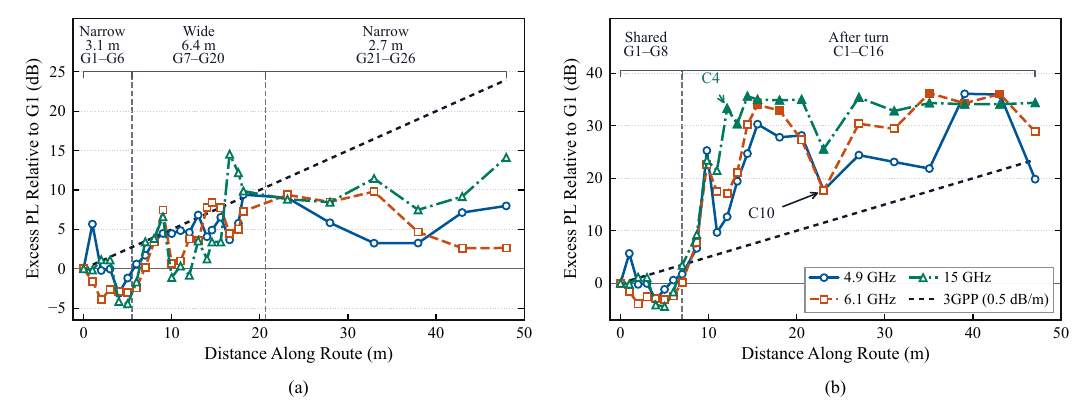}
\caption{Fifth-floor excess path loss relative to G1 along (a) G1--G26 and (b) G1--G8 followed by C1--C16. Widths in (a) are median wall-centerline spacings, excluding the open junction at G8--G9. Dashed lines show the 3GPP 0.5-dB/m slope. Filled markers denote PL above 128.03~dB.}
\label{fig:tap_routes}
\end{figure*}

To characterize indoor propagation beyond building entry, Fig.~\ref{fig:tap_routes} evaluates excess path 
loss referenced to G1,
\begin{equation}
R_i(f)=L_{\mathrm{ex},i}(f)-L_{\mathrm{ex},\mathrm{G1}}(f),
\label{eq:tap_route_relative}
\end{equation}
along two fifth-floor routes sharing the entry prefix G1--G8: the straight corridor G1--G26 and the 
turning route G1--G8 followed by vertical corridor C1--C16. Comparisons are shown at 4.9, 6.1, and 
15~GHz, where 6.1~GHz is the closest measured carrier to the upper 6-GHz IMT band~\cite{wrc23}.

Despite nearly identical total lengths, the two routes exhibit sharply contrasting attenuation
profiles. Along straight corridor G1--G26 in Fig.~\ref{fig:tap_routes}(a), relative excess path
loss remains low in the initial narrow section (G1--G6), rises modestly across the wider middle
section (G7--G20), and flattens in the far narrow section (G21--G26), staying below 15~dB across
all three bands. By contrast, turning at G8 into obstructed corridor~C in
Fig.~\ref{fig:tap_routes}(b) introduces an abrupt 4.95--7.51-dB excess-loss jump across the
1.65-m step from G8 to C1, followed by steep initial attenuation that pushes relative excess
loss above 30~dB across all three bands before leveling off at larger distances, with every
position from C4 onward exceeding the 128.03-dB threshold at 15~GHz. Within
corridor~C, a consistent local attenuation dip appears at C10 adjacent to an interior glass
panel. Regarding dynamic-range limits, most positions at 4.9 and 6.1~GHz remain well above the
noise floor (including C16 at 6.1~GHz, with a 13.7-dB peak SNR). At 15~GHz, however, excluding
the dip at C10 (15.7-dB peak SNR), the flat plateau beyond C5 approaches the 139-dB absolute
path-loss ceiling, so it represents a lower bound on the true 15-GHz attenuation. Comparing
both routes against the 0.5-dB/m indoor depth slope from 3GPP TR~38.901~\cite{3gpp38901}
illustrates the limitation of uniform distance scaling: at 6.1~GHz, the linear guide
overestimates the increment at G26 by 21.34~dB while underestimating C16 by 5.36~dB, and C16
incurs 26.25~dB greater excess loss than G26 despite a 0.91-m shorter path. Indoor O2I
attenuation is therefore governed primarily by discrete architectural transitions rather than
uniform propagation distance.

\begin{table*}[!t]
\centering
\caption{Measured O2I Excess Path Loss Versus 3GPP TR~38.901 Standard Values, Zone-Wise Uplink Coverage, and Required Extra Margin From 4.9 to 15~GHz}
\label{tab:sec3_operator_summary}
\begingroup
\fontsize{7.8}{9.4}\selectfont
\setlength{\tabcolsep}{2.6pt}
\renewcommand{\arraystretch}{1.14}
\begin{tabular*}{\textwidth}{@{\extracolsep{\fill}}crrrrrrrrr@{}}
\toprule
 & \multicolumn{2}{c}{Measured excess PL (dB)} & \multicolumn{2}{c}{3GPP O2I excess PL (dB)} & \multicolumn{4}{c}{Uplink coverage (\%)} & Extra margin\\
\cmidrule(lr){2-3}\cmidrule(lr){4-5}\cmidrule(lr){6-9}
$f$ & $\mu_{L_{\mathrm{ex}}}$ & $\sigma_{L_{\mathrm{ex}}}$ & Low & High & All & Straight corr. & Turning/stair. & Interior rooms & $\Delta M_{90}$\\
(GHz) &  &  & ($\sigma_P\!=\!4.4$) & ($\sigma_P\!=\!6.5$) &  &  &  &  & (dB)\\
\midrule
\textbf{4.9} & \textbf{24.23} & \textbf{11.23} & \textbf{19.79} & \textbf{36.16} & \textbf{93.4} & \textbf{100.0} & \textbf{87.0} & \textbf{94.6} & \textbf{0.00} \\
\midrule[0.3pt]
6.1 & 32.43 & 12.10 & 20.08 & 37.42 & 70.8 & 97.4 & 47.8 & 71.4 & 5.89 \\
8.0 & 29.00 & 14.76 & 20.47 & 38.47 & 64.2 & 94.9 & 35.9 & 67.9 & 8.89 \\
10.0 & 28.69 & 13.39 & 20.88 & 39.18 & 61.1 & 100.0 & 33.7 & 51.8 & 8.21 \\
15.0 & 32.86 & 12.54 & 21.88 & 40.70 & 35.0 & 78.2 & 10.9 & 14.3 & 10.78 \\
\bottomrule
\end{tabular*}
\par\vspace{2.5pt}
\begin{minipage}{\textwidth}
\fontsize{7.4}{8.6}\selectfont
The 4.9-GHz row serves as the 5G reference; across 2.9--4.6~GHz, overall uplink coverage 
remains 90.3\%--99.6\% ($\Delta M_{90}=0$~dB), with $\mu_{L_{\mathrm{ex}}}=20.36$--$26.68$~dB 
and $\sigma_{L_{\mathrm{ex}}}=11.54$--$12.04$~dB. Parentheses in the 3GPP columns give penetration standard deviations $\sigma_P$ (dB). The measured excess PL statistics and 3GPP TR~38.901~\cite{3gpp38901} reference values $PL_{\mathrm{tw}}(f)+0.5\,\overline{d}_{\mathrm{in}}$ ($\overline{d}_{\mathrm{in}}=13.30$~m) are evaluated over 124 CAD-registered corridor positions with complete eight-band data. Uplink coverage is the fraction of all 226 positions (78 straight corridor, 92 turning/stairwell, 56 interior rooms) satisfying $\mathrm{MAPL}_{\mathrm{UL}}=128.03$~dB, 
and $\Delta M_{90}=\max(0,\,PL_{90}-\mathrm{MAPL}_{\mathrm{UL}})$ is 
the extra margin required for 90\% overall coverage.
\end{minipage}
\endgroup
\end{table*}

\subsection{Summary of Propagation Findings}
\label{subsec:sec3_var_decomp}

Table~\ref{tab:sec3_operator_summary} summarizes the measured excess path-loss statistics alongside the 
3GPP TR~38.901 standard O2I values, zone-wise uplink coverage, and required extra margins from the 
4.9-GHz 5G reference through the 6.1--15-GHz upper mid-band, linking the overall CDF trends in 
Section~\ref{subsec:tap_overall} with the facade and corridor results in Section~\ref{subsec:tap_entry_indoor}. 
Compared with the 3GPP standard models evaluated, two major 
discrepancies emerge. First, the measured mean excess loss $\mu_{L_{\mathrm{ex}}}$ lies between the 3GPP 
low-loss (19.79--21.88~dB) and high-loss (36.16--40.70~dB) classes, rising by 8.63~dB overall from 
4.9 to 15~GHz with nonmonotonic dips at 8 and 10~GHz consistent with frequency-selective glass transmission 
(Fig.~\ref{fig:tap_facade}); by contrast, 3GPP predicts smaller, strictly monotonic increments of only 
2.09~dB (low-loss) and 4.54~dB (high-loss). Second, the measured spatial standard deviation 
$\sigma_{L_{\mathrm{ex}}}$ stays large at 11.23--14.76~dB and peaks at 8~GHz, where glass- and 
concrete-facing paths diverge most strongly.

Comparing uplink coverage across the three indoor zone types in Table~\ref{tab:sec3_operator_summary} 
further highlights how strongly building geometry governs upper mid-band performance. At the 4.9-GHz 
reference, all three zones achieve high coverage (87.0\%--100.0\%) without additional margin, and the 
lower bands (2.9--4.6~GHz) similarly sustain 90.3\%--99.6\% overall coverage. Above 6~GHz, however, 
coverage splits sharply by architectural structure: across 6.1--10~GHz, straight glass-entry corridors 
maintain 94.9\%--100.0\% coverage, whereas turning corridors and stairwells fall to 33.7\%--47.8\% and 
enclosed interior rooms drop to 51.8\%--71.4\%, requiring 5.89--8.89~dB of extra margin for 90\% 
whole-building coverage. At 15~GHz, straight corridors still retain 78.2\% coverage while turning 
corridors and enclosed rooms collapse to 10.9\% and 14.3\%, respectively ($\Delta M_{90}=10.78$~dB). 
These results confirm that standard 3GPP models based on binary facade classes and uniform linear depth 
scaling cannot capture layout-dependent upper mid-band coverage gaps. Because facade accessibility, 
corridor turns, and interior partitions co-vary within a single measured building, 
Section~\ref{sec:factor_screening} uses randomized synthetic buildings and SPVIM screening to extract 
the most informative geometric factors for the path-loss model developed in Section~\ref{sec:coverage_model}.

\section{Geometric Factor Extraction for O2I Coverage}
\label{sec:factor_screening}

\begin{figure*}[!t]
\centering
\includegraphics[width=\textwidth]
{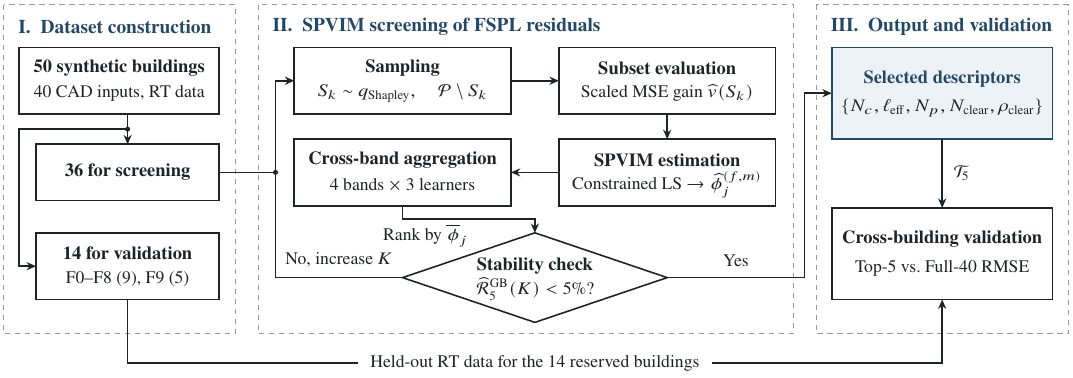}
\caption{Algorithmic workflow of SPVIM-based geometric descriptor screening and out-of-sample predictive validation on reserved buildings.}
\label{fig:ch4_framework}
\end{figure*}

This section evaluates 40 CAD-derived descriptors across diverse
synthetic buildings and selects a compact input set for PL
modeling. SPVIM measures their predictive importance, and
the reserved buildings test whether the five selected descriptors
preserve out-of-sample predictive accuracy across new layouts. Fig.~\ref{fig:ch4_framework} summarizes the workflow.
\subsection{Candidate Geometric Factors}
\label{subsec:geometry_descriptors}
To systematically characterize the geometric conditions
associated with O2I propagation, 40 candidate descriptors
are constructed from building CAD models, material assignments,
and Tx/Rx coordinates. These descriptors capture both
link-specific geometric relationships and building-level
structural characteristics, providing a multi-scale
representation beyond conventional distance- and
penetration-based parameters.

As summarized in Table~\ref{tab:candidate_descriptors_40},
the descriptors are organized into four groups according
to the type of geometric information they represent:
\emph{facade geometry and entry accessibility}
(17 descriptors), covering window availability, opening
dimensions, incidence geometry, and facade material contacts;
\emph{interior geometry and obstruction} (12 descriptors),
covering internal material contacts, wall distribution,
door geometry, and post-entry obstructions;
\emph{spatial configuration and building scale}
(6 descriptors), describing Tx/Rx locations and building
dimensions; and \emph{indoor topology and connectivity}
(5 descriptors), characterizing graph-based spatial
connections and topological properties. These groups
provide complementary and potentially overlapping
geometric information, motivating a systematic
assessment of their predictive contributions.

In Table~\ref{tab:candidate_descriptors_40}, $\mathcal W$
denotes the window set, $\mathcal V\subseteq\mathcal W$
contains windows with unobstructed exterior Tx-to-window
connections, and $\mathcal C\subseteq\mathcal V$ further
requires no internal panel contacts along the window-to-Rx
segment. Here, $A_w$ and $A_F$ denote the window area and
gross facade area, respectively; $d_{tw}$ and $d_{wr}$
are the Tx-to-window and window-to-Rx distances, and
$q_w$ counts internal panel contacts along the latter
segment. The vectors $\mathbf t$ and $\mathbf r$ denote
the Tx and Rx positions, while $\mathbf n$ and $\mathbf e$
represent unit surface normals and direction vectors.
The signed window-edge margin at the first facade
intersection is denoted by $\mu_*$.

The sets $H_F$ and $H_I$ contain facade and internal-sheet
contacts along the direct Tx--Rx segment, respectively.
Each contact $h$ has material label $m_h$, thickness
$\tau_h$, and absolute incidence cosine $c_h$.
The labels $\mathrm c$, $\mathrm g$, and $\mathrm w$
represent concrete, glass, and wood, respectively.
The sets $\mathcal F$, $\mathcal I$, and $\mathcal D$
denote facade segments, internal wall segments, and doors,
respectively. Here, $L_h$ is wall-segment length,
$B_x$ and $B_y$ are the building dimensions, and
$B_3(\mathbf r_{xy})$ denotes a horizontal disk of
radius 3~m centered at the Rx.

The corridor and room polygons are denoted by
$\mathcal P_{\mathrm{corridor}}$ and
$\mathcal P_{\mathrm{rooms}}$, respectively.
For the indoor connectivity graph $\mathcal G=(V,E)$,
$\mathcal A$ denotes the candidate entry-node set,
$s_r$ is the Rx node, and $\deg_{\mathcal G}(s_r)$
is its node degree. The functions $D_{\mathcal G}$
and $H_{\mathcal G}$ denote shortest-path graph
distance and minimum hop count, respectively.
Undefined geometric quantities are explicitly distinguished from valid
zero values.

The 40 scalar descriptors form the candidate index set
$\mathcal P=\{1,\ldots,40\}$. Frequency defines the
prediction setting rather than a candidate descriptor.
The subsequent SPVIM analysis identifies informative
geometric descriptors for compact O2I path-loss modeling.

\begin{table*}[!t]
\caption{Candidate geometric descriptors used in the SPVIM
analysis, grouped by the type of geometric information
they represent.}
\label{tab:candidate_descriptors_40}
\centering
\begingroup
\fontsize{8}{9.2}\selectfont
\setlength{\tabcolsep}{2.5pt}
\renewcommand{\arraystretch}{1.12}
\begin{tabularx}{\textwidth}{@{}r >{\raggedright\arraybackslash}p{0.165\textwidth} >{\raggedright\arraybackslash}X @{\hspace{11pt}} r >{\raggedright\arraybackslash}p{0.165\textwidth} >{\raggedright\arraybackslash}X@{}}
\toprule
\textbf{ID} & \textbf{Descriptor} & \textbf{Definition} & \textbf{ID} & \textbf{Descriptor} & \textbf{Definition} \\
\midrule
\addlinespace[3pt]
\multicolumn{6}{@{}l}{\textbf{I. Facade geometry and entry accessibility (17 descriptors)}} \\
\addlinespace[2pt]
1 & Window count & $|\mathcal W|$ & 10 & Minimum via-window distance & $\min_{w\in\mathcal V}(d_{tw}+d_{wr})$ \\
2 & Total window area & $\sum_{w\in\mathcal W}A_w$ & 11 & First-hit window edge margin & $\mu_*=\max_{w\text{ on }F_*}(a_w/2-|s_*-s_w|)$ \\
3 & Accessible-window area & $\sum_{w\in\mathcal V}A_w$ & 12 & Edge-margin availability & $\mathbf1\{\mu_*\text{ is finite}\}$ \\
4 & Facade window-area ratio & $\dfrac{\sum_{w\in\mathcal W}A_w}{A_F}$ & 13 & Facade concrete contacts & $\sum_{h\in H_F}\mathbf1\{m_h=\mathrm c\}$ \\
5 & Largest accessible-window area & $\max_{w\in\mathcal V}A_w$ & 14 & Facade glass contacts & $\sum_{h\in H_F}\mathbf1\{m_h=\mathrm g\}$ \\
6 & Nearest accessible window--Rx & $\min_{w\in\mathcal V}d_{wr}$ & 15 & Facade wood contacts & $\sum_{h\in H_F}\mathbf1\{m_h=\mathrm w\}$ \\
7 & Tx-nearest-window incidence & $|\mathbf n_{\bar w,xy}^{\mathsf T}\mathbf e_{\bar wt,xy}|$ & 16 & Facade effective traversal & $\sum_{h\in H_F,\,c_h\geq0.1}\tau_h/c_h$ \\
8 & Clear accessible-window count & $N_{\mathrm{clear}}=|\mathcal C|$ & 17 & Nearest-facade distance & $\min_{h\in\mathcal F}\operatorname{dist}(\mathbf r_{xy},h)$ \\
9 & Clear accessible-window area ratio & $\rho_{\mathrm{clear}}=\dfrac{\sum_{w\in\mathcal C}A_w}{\sum_{w\in\mathcal V}A_w}$ & & & \\
\addlinespace[3pt]
\multicolumn{6}{@{}l}{\textbf{II. Interior geometry and obstruction (12 descriptors)}} \\
\addlinespace[2pt]
18 & Internal concrete contacts & $N_c=\sum_{h\in H_I}\mathbf1\{m_h=\mathrm c\}$ & 24 & Internal concrete-wall length & $\sum_{h\in\mathcal I_{\mathrm c}}L_h$ \\
19 & Internal glass contacts & $\sum_{h\in H_I}\mathbf1\{m_h=\mathrm g\}$ & 25 & Internal wood-wall length & $\sum_{h\in\mathcal I_{\mathrm w}}L_h$ \\
20 & Internal wood contacts & $\sum_{h\in H_I}\mathbf1\{m_h=\mathrm w\}$ & 26 & Total open-door width & $\sum_{o\in\mathcal D_{\mathrm{open}}}a_o$ \\
21 & Internal effective traversal & $\ell_{\mathrm{eff}}=\sum_{h\in H_I,\,c_h\geq0.1}\tau_h/c_h$ & 27 & Nearest door--Rx distance & $\min_{o\in\mathcal D}\|\mathbf r_{xy}-\mathbf u_{o,xy}\|_2$ \\
22 & Minimum post-entry panel count & $N_p=\min_{w\in\mathcal V}q_w$ & 28 & Local internal-wall length & $\sum_{h\in\mathcal I}\operatorname{len}(h\cap B_3(\mathbf r_{xy}))$ \\
23 & Internal wall density & $\dfrac{\sum_{h\in\mathcal I}L_h}{B_xB_y}$ & 29 & Nearest internal-wall distance & $\min_{h\in\mathcal I}\operatorname{dist}(\mathbf r_{xy},h)$ \\
\addlinespace[3pt]
\multicolumn{6}{@{}l}{\textbf{III. Spatial configuration and building scale (6 descriptors)}} \\
\addlinespace[2pt]
30 & Local x-depth proxy & $r_x$ & 33 & Building y-span & $B_y$ \\
31 & Tx height & $t_z$ & 34 & Corridor area & $\operatorname{area}(\mathcal P_{\mathrm{corridor}})$ \\
32 & Building x-span & $B_x$ & 35 & Room count & $|\mathcal P_{\mathrm{rooms}}|$ \\
\addlinespace[3pt]
\multicolumn{6}{@{}l}{\textbf{IV. Indoor topology and connectivity (5 descriptors)}} \\
\addlinespace[2pt]
36 & Rx node degree & $\deg_{\mathcal G}(s_r)$ & 39 & Room-graph edge count & $|E(\mathcal G)|$ \\
37 & Room-graph distance & $\min_{a\in\mathcal A}D_{\mathcal G}(a,s_r)$ & 40 & Room-graph bridge count & $|\operatorname{bridges}(\mathcal G)|$ \\
38 & Room-graph route hop count & $\min_{a\in\mathcal A}H_{\mathcal G}(a,s_r)$ & & & \\
\bottomrule
\end{tabularx}
\par\vspace{3pt}\noindent
\parbox{\textwidth}{\fontsize{7.5}{9}\selectfont
$A_F$ denotes the gross facade area, including window openings.
$\bar w$ is the accessible window nearest to the Tx; $F_*$ is the first-hit facade plane, $a_w$ is the width of window $w$, and $s_*$ and $s_w$ are the along-facade coordinates of the first-hit point and the center of window $w$.
For each door $o\in\mathcal D$, $a_o$ and $\mathbf u_{o,xy}$ denote its opening width and horizontal center position, with $\mathcal D_{\mathrm{open}}\subseteq\mathcal D$ denoting open doors.
Material labels $\mathrm c$, $\mathrm g$, and $\mathrm w$ denote concrete, glass, and wood, respectively.
$\deg_{\mathcal G}(s_r)$ denotes the degree of the Rx node in the room graph;
$\mathbf1\{\cdot\}$ is the indicator function.}
\endgroup
\end{table*}

\subsection{Synthetic Dataset and RT Simulation}
\label{subsec:descriptor_data}

\begin{figure*}[!t]
\centering
\includegraphics[width=.98\textwidth]
{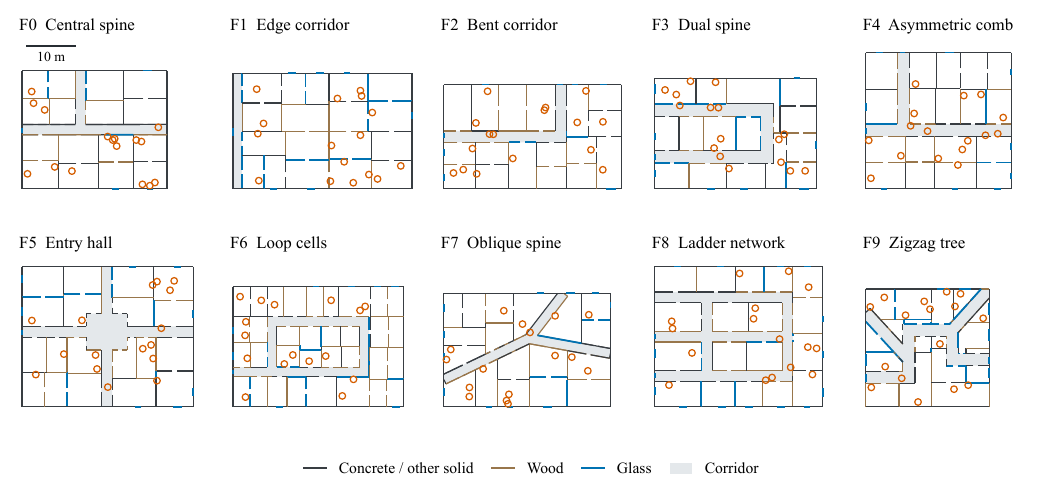}
\caption{Illustration of the generated synthetic
building layouts. Archetypes F0--F8 are used for
descriptor screening. F9 is held out for cross-layout
predictive validation.}
\label{fig:ch4_layouts}
\end{figure*}

The development ensemble contains 36 synthetic buildings, with four
realizations of each layout archetype F0--F8 (Fig.~\ref{fig:ch4_layouts}). Variations in room
geometry, partitions, corridors, and entry configurations provide
geometric diversity beyond the single measured building. Layout
acceptance requires a room area of at least 10~m$^2$, a minimum
bounding-rectangle short side of 3~m, and an aspect ratio not exceeding
3.2. Erosion by 1.25~m must leave a connected usable core, and
reopening must recover at least 85\% of the room area. 

Each development building contains 16 nominal Rx positions (1.6~m height)
evaluated at 2.9, 6.1, 8, and 15~GHz. Concrete, glass, and wood adopt ITU-R
P.2040-3~\cite{itu2040} parameters---relative permittivities 5.24, 6.31,
and 1.99; conductivities $0.0462f^{0.7822}$, $0.0036f^{1.3394}$, and
$0.0047f^{1.0718}$~S/m ($f$ in GHz)---with thicknesses of 200, 12, and
55~mm, respectively. Sionna RT 1.2.2 runs with vertically polarized isotropic antennas,
$5\times10^6$ rays per Tx, a maximum interaction depth of eight, and two
numerical seeds (42 and 43) for stochastic sampling. LoS, specular
reflection, refraction, and diffraction (including edge diffraction) are
enabled; diffuse scattering is disabled. For Rx $i$ in building $b$, the
target is the mean PL in dB:
\begin{equation}
Y_{bi}(f)=\frac{1}{2}
\left[PL_{bi}^{(42)}(f)+PL_{bi}^{(43)}(f)\right].
\label{eq:ch4_rt_target}
\end{equation}
A reserved cohort of 14 buildings (nine from represented archetypes and
five from F9) uses the same settings.

\subsection{SPVIM-Based Factor Extraction}
\label{subsec:spvim}
\label{subsec:screening_objective}

\subsubsection{Excess path-loss prediction}

For a candidate subset $S\subseteq\mathcal P$, the predictor learns
the residual relative to FSPL:
\begin{equation}
\begin{aligned}
r_{bi}(f)
&=Y_{bi}(f)-\operatorname{FSPL}(f,d_{bi}),\\
\widehat Y_{bi}(S,f)
&=\operatorname{FSPL}(f,d_{bi})
+\widehat h_{S,-\kappa(b)}(\mathbf x_{bi,S}),
\end{aligned}
\label{eq:ch4_residual_prediction}
\end{equation}
where $d_{bi}$ is the three-dimensional Tx--Rx distance and
$\mathbf x_{bi,S}$ contains only the descriptors indexed by $S$.
The subscript $-\kappa(b)$ identifies a predictor fitted to the
other building folds. Each coalition uses the same building
geometries and RT observations with a different predictor input
set. The fixed reference preserves the prescribed
frequency--distance dependence.
The 36 development buildings are divided into three fixed outer
folds of 12 buildings. All receivers from a building remain
in the same fold. The fitted predictor is evaluated on the excluded
12 buildings, and rotation over the three folds supplies one
out-of-fold prediction for every valid observation. Ridge regression,
gradient-boosted decision trees (GBDT), and extremely randomized
trees (ExtraTrees) provide three prediction settings at each
frequency.

Suppressing frequency and learner indices, the building-balanced
prediction risk and subset value are
\begin{equation}
\begin{aligned}
\widehat R(S)
&=\sum_{b,i}w_{bi}
\left[Y_{bi}-\widehat Y_{bi}(S)\right]^2,\\
\widehat v(S)
&=\frac{\widehat R(\varnothing)-\widehat R(S)}
{\widehat{\operatorname{Var}}_w(Y)},
\qquad
w_{bi}=\frac{1}{36n_b(f)},
\end{aligned}
\label{eq:ch4_risk_value}
\end{equation}
where $n_b(f)$ is the number of valid receivers in building $b$ at
frequency $f$. Each building receives equal total weight. The
normalizing variance is
$\widehat{\operatorname{Var}}_w(Y)=\sum_{b,i}w_{bi}(Y_{bi}-\bar Y_w)^2$,
where $\bar Y_w=\sum_{b,i}w_{bi}Y_{bi}$. The normalizing variance
is computed from the original PL values $Y$.
For the empty subset, $\widehat v(\varnothing)=0$, and a positive value denotes an
improvement over FSPL plus a training-only mean correction.

\subsubsection{Marginal contribution and Shapley importance}

Geometric descriptors contain overlapping or complementary
information, so their predictive gains depend on the available
inputs. The Shapley population
variable importance measure (SPVIM) addresses this issue by averaging
predictive gains over descriptor combinations~\cite{williamson2020spvim}.
A subset is referred to as a coalition. For descriptor $j$ and a
coalition $S\subseteq\mathcal P\setminus\{j\}$, the marginal gain is
\begin{equation}
\Delta_j(S)=v(S\cup\{j\})-v(S).
\label{eq:ch4_marginal_contribution}
\end{equation}
This quantity measures the incremental predictive value gained when
descriptor $j$ is added to the inputs already contained in $S$. The predictors
for the two input sets are fitted separately under the same
building-held-out protocol.

The Shapley importance is
\begin{equation}
\phi_j=
\sum_{S\subseteq\mathcal P\setminus\{j\}}
\frac{|S|!\,(p-|S|-1)!}{p!}
\left[v(S\cup\{j\})-v(S)\right].
\label{eq:ch4_shapley_definition}
\end{equation}
The weight equals $1/[p\binom{p-1}{|S|}]$: each subset size receives
the same total weight, and coalitions of the same size are weighted
equally. A large score therefore indicates a large average marginal
predictive gain. The Shapley allocation satisfies
$\sum_{j=1}^{p}\phi_j=v(\mathcal P)-v(\varnothing)$.

Using the held-out values in \eqref{eq:ch4_risk_value}, the scores
allocate predictive gains beyond the FSPL reference among the
correlated descriptors for the specified learners and
evaluation design.

\subsubsection{Coalition sampling and estimation}

Exact evaluation requires values for $2^{40}$ possible subsets.
Instead, nonempty proper subsets are sampled according to the
Shapley regression distribution~\cite{lundberg2017unified,covert2021improving}
\begin{equation}
q(S)\propto
\frac{p-1}
{\binom{p}{|S|}\,|S|\,(p-|S|)},
\qquad 0<|S|<p.
\label{eq:ch4_coalition_sampling}
\end{equation}
Each draw is paired with its complement $\mathcal P\setminus S$~\cite{covert2021improving}.
The same coalition records are used across the four frequencies
and three learners.

For sampled coalition $S_k$, let $z_{kj}=\mathbf 1\{j\in S_k\}$.
The importance scores are estimated jointly by
\begin{equation}
\begin{aligned}
\widehat{\boldsymbol\phi}
&=\underset{\boldsymbol\beta\in\mathbb R^p}
{\operatorname{arg\,min}}
\frac{1}{K}\sum_{k=1}^{K}
\left[\widehat v(S_k)-\sum_{j=1}^{p}z_{kj}\beta_j\right]^2,\\
&\text{subject to}\quad
\sum_{j=1}^{p}\beta_j=\widehat v(\mathcal P).
\end{aligned}
\label{eq:ch4_spvim_wls}
\end{equation}
The response of this regression is the predictive value of a
coalition, and its inputs indicate which descriptors are present.
The empty-coalition intercept is fixed at zero, while the constraint
allocates the full-coalition gain among all descriptors. Shapley
weighting is incorporated through \eqref{eq:ch4_coalition_sampling},
giving the sampled records equal regression weight.
Repeated coalitions retain their multiplicities when their
previously evaluated risks are reused.

The subset predictors capture nonlinear and interacting
descriptor effects, while \eqref{eq:ch4_spvim_wls} allocates their
predictive value among the descriptors.

\subsubsection{Ranking aggregation and sampling stability}

A common descriptor ranking is obtained by uniformly averaging
the signed SPVIM scores across the four frequencies and three
learners:
\begin{equation}
\overline\phi_j=
\frac{1}{|\mathcal F|\,|\mathcal M|}
\sum_{f\in\mathcal F}\sum_{m\in\mathcal M}
\widehat\phi_j^{(f,m)},
\label{eq:ch4_macro_importance}
\end{equation}
where $\mathcal F=\{2.9,6.1,8,15\}$~GHz and
$\mathcal M=\{\mathrm{Ridge},\allowbreak\mathrm{GBDT},
\mathrm{ExtraTrees}\}$. The final ranking is determined
by the average signed importance.

Since exhaustive coalition evaluation is computationally
infeasible, coalition sampling is performed progressively,
with the importance estimates and selection stability
examined at increasing sampling budgets. Two aspects
are considered: the evolution of the estimated importance
scores and the likelihood of future changes in Top-5
membership.

\begin{figure*}[!t]
\centering
\includegraphics[width=\textwidth]{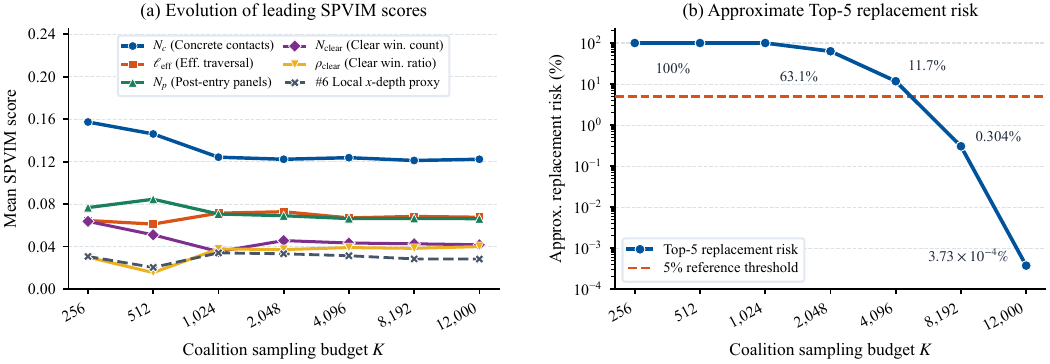}
\caption{Sampling stability of SPVIM-based descriptor
selection. (a) Evolution of leading descriptor importance
scores with increasing coalition budget.
(b) Approximate future Top-5 replacement risk based
on Gaussian/Brownian boundary-crossing analysis.}
\label{fig:ch4_sampling_stability}
\end{figure*}

Fig.~\ref{fig:ch4_sampling_stability}(a) illustrates
the evolution of the leading descriptor scores as
the number of sampled coalitions increases.
The scores exhibit noticeable variations at small
budgets but become progressively more stable beyond
$K=2\,048$. The selected five descriptors also
remain separated from the nearest competing
descriptor at larger budgets. The analysis
below evaluates replacement risk jointly with these score gaps.

To assess whether continued coalition sampling may
alter the selected descriptors, a Gaussian/Brownian
boundary-crossing approximation is employed.
The constrained Shapley regression estimator admits
an asymptotically linear representation under standard
regularity conditions, providing a basis for approximating
its cumulative sampling fluctuations by a Gaussian process.

Let $\mathcal T_5$ denote the selected five-descriptor
set, and let $\widehat{\boldsymbol\phi}(K)$ and
$\widehat{\mathbf V}(K)$ denote the macro-average
importance estimates and their joint sampling covariance,
respectively. For $i\in\mathcal T_5$ and
$j\notin\mathcal T_5$, the estimated score difference
and its sampling variance are defined as
\begin{equation}
\begin{aligned}
\widehat\Delta_{ij}(K)
&=\widehat\phi_i(K)-\widehat\phi_j(K),\\
\widehat s_{ij}^{\,2}(K)
&=\widehat V_{ii}(K)+\widehat V_{jj}(K)
-2\widehat V_{ij}(K).
\end{aligned}
\label{eq:ch4_pairwise_sampling_gap}
\end{equation}

Under an idealized Gaussian-increment model with
a normal posterior approximation for the unknown
score difference, Brownian first-passage analysis
provides the following pairwise replacement-risk
approximation:
\begin{equation}
\widehat p_{ij}^{\mathrm{GB}}(K)
=
2\Phi\!\left(
-\frac{\widehat\Delta_{ij}(K)}
{\widehat s_{ij}(K)}
\right),
\quad \widehat\Delta_{ij}(K)>0,
\label{eq:ch4_pairwise_brownian_risk}
\end{equation}
where $\Phi(\cdot)$ denotes the standard normal
cumulative distribution function.

A change in Top-5 membership requires at least
one unselected descriptor to exceed a selected
descriptor. Applying the union bound to the
$5\times35$ selected--unselected comparisons gives
\begin{equation}
\widehat{\mathcal R}_{5}^{\mathrm{GB}}(K)
=
\min\!\left\{
1,\,
\sum_{i\in\mathcal T_5}
\sum_{j\notin\mathcal T_5}
\widehat p_{ij}^{\mathrm{GB}}(K)
\right\}.
\label{eq:ch4_top5_brownian_risk}
\end{equation}

As shown in Fig.~\ref{fig:ch4_sampling_stability}(b),
the estimated replacement risk decreases substantially
over the evaluated sampling budgets, falling below
the 5\% reference at $K=8\,192$ and reaching
$3.733\times10^{-4}\%$ at $K=12\,000$.
The score trajectories and the Gaussian/Brownian risk
diagnostic support numerical stability over the displayed
sampling budgets, which extend to $K=12\,000$ coalition records.
This assessment concerns coalition-sampling variability on
the fixed building ensemble.

\subsection{Extraction Results and Cross-Building Validation}
\label{subsec:factor_results}
\label{subsec:reserved_validation}

\begin{figure}[!t]
\centering
\includegraphics[width=0.94\columnwidth]
{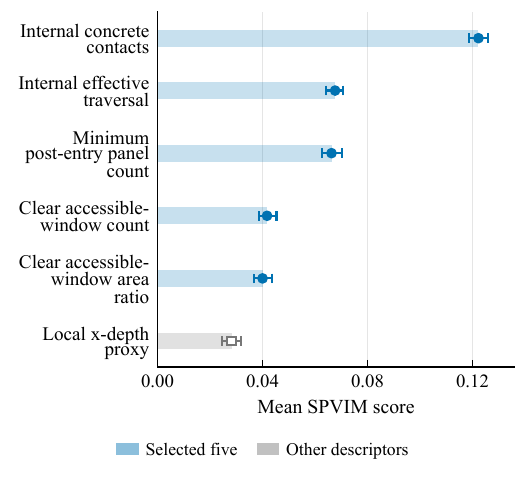}
\caption{Aggregate SPVIM importance scores of the six leading
geometric descriptors at $K=12\,000$.}
\label{fig:ch4_ranking}
\end{figure}

\begin{figure}[!t]
\centering
\includegraphics[width=\columnwidth]
{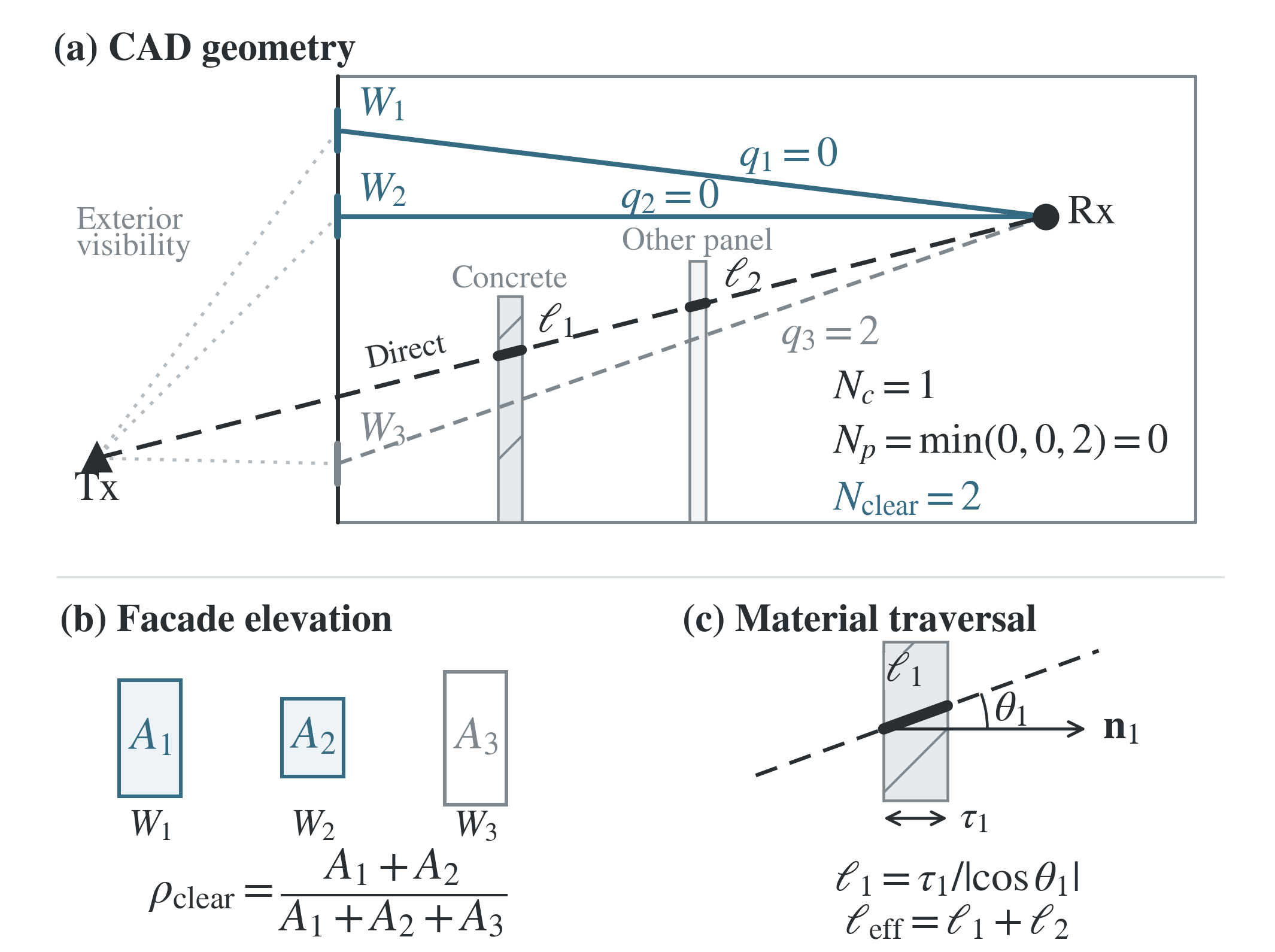}
\caption{Extraction of the five geometric descriptors.
(a) Direct and window-based connections in the
CAD floor plan. (b) Clear-window area fraction.
(c) Effective material traversal length.}
\label{fig:ch5_model_framework}
\end{figure}

Based on the aggregate SPVIM ranking in
Fig.~\ref{fig:ch4_ranking}, five geometric descriptors
are selected:
\begin{equation}
\mathbf x_i^\star=
\left(
N_{c,i},\ell_{\mathrm{eff},i},N_{p,i},
N_{\mathrm{clear},i},\rho_{\mathrm{clear},i}
\right)^{\mathsf T}.
\label{eq:ch4_selected_inputs}
\end{equation}
These five descriptors naturally group into two physical
mechanisms: interior structural obstruction ($N_c$,
$\ell_{\mathrm{eff}}$, and $N_p$) and clear-window entry
accessibility ($N_{\mathrm{clear}}$ and $\rho_{\mathrm{clear}}$).
Fig.~\ref{fig:ch5_model_framework} illustrates
the extraction of the selected descriptors
from the building CAD geometry, material
assignments, and Tx/Rx coordinates.

In Fig.~\ref{fig:ch5_model_framework}(a),
the direct Tx--Rx segment intersects one
internal concrete wall and another material
panel, yielding $N_c=1$.
For a panel of thickness $\tau_h$ and incidence
angle $\theta_h$ relative to its surface normal,
the effective traversal length is
$\ell_h=\tau_h/|\cos\theta_h|$.
Summing the contributions of the eligible
internal panels gives
$\ell_{\rm eff}=\ell_1+\ell_2$
in Fig.~\ref{fig:ch5_model_framework}(c).
Both descriptors exclude exterior-facade
crossings.

Let $\mathcal V$ denote the set of Tx-visible
facade windows and $q_w$ the number of internal
panel contacts along the segment connecting
the center of window $w$ to the Rx.
The three candidate windows in
Fig.~\ref{fig:ch5_model_framework}(a) yield
$(q_1,q_2,q_3)=(0,0,2)$.
Thus, the minimum post-entry panel count
is $N_p=\min_w q_w=0$, and the clear-window
count is $N_{\rm clear}=2$.

Defining $\mathcal C=\{w\in\mathcal V:q_w=0\}$,
the clear-window area fraction in
Fig.~\ref{fig:ch5_model_framework}(b) is
\begin{equation}
 \rho=
 \frac{\sum_{w\in\mathcal C}A_w}
 {\sum_{v\in\mathcal V}A_v}
 =\frac{A_1+A_2}{A_1+A_2+A_3},
 \label{eq:ch5_clear_fraction}
\end{equation}
where $A_w$ denotes the area of window $w$.

To verify whether the five selected descriptors preserve predictive
accuracy beyond the 36 development buildings, we evaluate held-out
predictions on the 14 reserved buildings, comprising nine new
same-rule layouts from archetypes F0--F8 and five buildings from
the unseen F9 archetype. At each frequency in
$\{2.9,6.1,8,15\}$~GHz, Ridge, GBDT, and ExtraTrees are fitted on all
36 development buildings under the same FSPL-residual formulation
in~\eqref{eq:ch4_residual_prediction}, comparing three input sets:
the FSPL baseline with no geometric descriptors, the full set of 40
descriptors (Full-40), and the five selected descriptors (Top-5).
Performance is measured by building- and frequency-balanced
root-mean-square error (RMSE) across
all valid receivers in each cohort.

\begin{figure}[!t]
\centering
\includegraphics[width=\columnwidth]{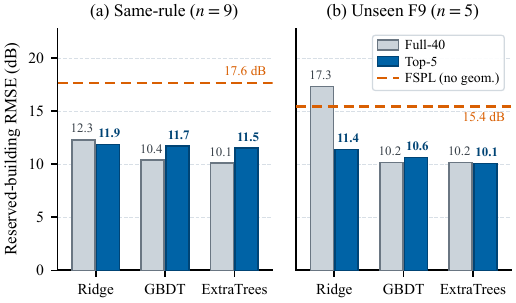}
\caption{Out-of-sample predictive validation on the 14 reserved buildings (a) nine same-rule layouts and (b) five unseen F9 layouts.}
\label{fig:ch4_predictive_utility}
\end{figure}

Across all 14 reserved buildings, Top-5 reduces RMSE from 16.88~dB
under the FSPL baseline to 11.70~dB for Ridge, 11.35~dB for GBDT,
and 11.03~dB for ExtraTrees, achieving a 5.18--5.85~dB gain with
only one-eighth of the candidate inputs. On the nine same-rule
buildings in Fig.~\ref{fig:ch4_predictive_utility}(a), Top-5 already
outperforms Full-40 under Ridge at 11.86 versus 12.30~dB, while
capturing over 80\% of the Full-40 RMSE reduction over the 17.64-dB
FSPL baseline under GBDT and ExtraTrees (11.73 and 11.53~dB versus
10.41 and 10.13~dB). The benefit of compact selection is even clearer
on the five unseen F9 buildings in Fig.~\ref{fig:ch4_predictive_utility}(b).
Under Ridge, Full-40 overfits the development archetypes and degrades
to 17.34~dB, performing worse than the 15.44-dB FSPL baseline, whereas
Top-5 reaches 11.40~dB and improves on Full-40 by 5.94~dB. Under the
tree ensembles on F9, Top-5 slightly outperforms Full-40 with ExtraTrees
at 10.06 versus 10.16~dB and stays within 0.49~dB under GBDT at 10.65
versus 10.15~dB. Together, these results confirm that SPVIM isolates
five compact descriptors that generalize reliably to unseen building
layouts while avoiding high-dimensional overfitting. Physically, these
descriptors separate into indoor structural obstruction ($N_c$,
$\ell_{\mathrm{eff}}$, and $N_p$) and clear-window accessibility
($N_{\mathrm{clear}}$ and $\rho_{\mathrm{clear}}$), providing a
validated input basis for the analytical model in
Section~\ref{sec:coverage_model}.

\section{Geometry-Coupled O2I Path-Loss Model}
\label{sec:coverage_model}
\subsection{Model Formulation}
\label{subsec:ch5_construction}
Guided by the two groups of geometric descriptors identified in
Section~\ref{sec:factor_screening}, we express the geometric
attenuation in the geometry-coupled O2I (GC-O2I) path-loss
model as a structural obstruction term and a
window-accessibility term. The three obstruction descriptors
$N_c$, $\ell_{\rm eff}$, and $N_p$ quantify the direct-path
concrete contacts, the effective material traversal length, and
the minimum post-entry obstruction via accessible windows,
respectively. Because these descriptors provide complementary
geometric information, they are combined into a composite
obstruction index $Z$.

For window accessibility, $N_{\rm clear}$ and $\rho_{\rm clear}$
characterize the same set of unobstructed windows $\mathcal C$
by count and by area fraction, respectively. Under approximately uniform illumination, each window
intercepts incident power in proportion to its opening area,
and incoherent superposition weights the clear and obstructed
transmission coefficients by their respective area fractions.
Consequently, the clear-window area fraction
$\rho=\rho_{\rm clear}$ serves as the incident-power weight of
unobstructed connections in the overall transmission factor,
making a separate window-count term unnecessary. When no clear window exists, $\rho$ naturally
reduces to zero, and its area-normalized form facilitates
comparison across buildings with different window sizes and
layouts. Accordingly, GC-O2I adopts four geometric inputs
$\mathbf{x}=(N_c,\ell_{\rm eff},N_p,\rho)^{\mathsf T}$:
\begin{equation}
\begin{aligned}
\widehat{PL}(f,d,\mathbf{x})
={}&\mathrm{FSPL}(f,d)+L_{\rm freq}(f)\\
&+L_{\rm blk}(Z)+L_{\rm win}(\rho),
\end{aligned}
\label{eq:ch5_model}
\end{equation}
where
\begin{equation}
\begin{aligned}
L_{\rm freq}(f)
&=10\Delta\gamma
\log_{10}\left(\frac{f}{f_{\rm ref}}\right),\\
L_{\rm blk}(Z)
&=10\log_{10}
\frac{1+\eta}{10^{-Z/10}+\eta},\\
L_{\rm win}(\rho)
&=10\log_{10}\frac{1}{(1-\rho)T_{\rm obs}+\rho T_{\rm clr}},
\end{aligned}
\label{eq:ch5_components}
\end{equation}
with
\begin{equation}
Z=w_cN_c+w_{\ell}\ell_{\rm eff}+w_pN_p.
\label{eq:ch5_zrt}
\end{equation}

Here, $\mathrm{FSPL}(f,d)=20\log_{10}(4\pi fd/c)$
is the free-space path loss at frequency $f$
and three-dimensional Tx--Rx distance $d$,
where $c$ is the speed of light.
The term $L_{\rm freq}$ captures the additional
frequency dependence beyond free-space propagation,
with $f_{\rm ref}=2.9$~GHz and excess frequency
exponent $\Delta\gamma$.
The structural obstruction loss $L_{\rm blk}$
is governed by the composite obstruction index $Z$,
while the window-accessibility loss $L_{\rm win}$
weights the effective power transmission coefficients
$T_{\rm clr}$ and $T_{\rm obs}$ of clear and obstructed
window connections by the clear-window area fraction $\rho$.

\subsubsection{Structural obstruction loss}

The cross-building screening in
Section~\ref{sec:factor_screening} identifies
$N_c$, $\ell_{\rm eff}$, and $N_p$ as the
dominant structural obstruction descriptors.
The first two descriptors quantify material
obstruction along the direct Tx--Rx segment.
The third captures the minimum remaining
obstruction among alternative window-based
connections.

These complementary geometric measures are
combined into the composite obstruction index
$Z$ in~\eqref{eq:ch5_zrt}.
To establish a common attenuation scale,
the marginal excess-loss response of each
descriptor $x_j\in\{N_c,\ell_{\rm eff},N_p\}$
is estimated from the RT results of the
36 development buildings by linear regression controlling for $\log_{10} f$.
The adopted weights are
$w_c=8.10$~dB/contact,
$w_{\ell}=13.92$~dB/m, and
$w_p=4.56$~dB/panel.
Since the descriptors are correlated and
may correspond to different geometric
connections, $Z$ provides an empirical
measure of the aggregate obstruction severity.
As structural obstruction increases,
propagation components sensitive to the
intervening materials are progressively
attenuated, while reflection, diffraction,
and scattering may sustain a residual
received power.
To capture this behavior, the received power
is modeled as the incoherent sum of an
obstruction-sensitive component and a
residual component,
\begin{equation}
 P(Z)=P_s10^{-Z/10}+P_b,
 \label{eq:ch5_block_power}
\end{equation}
where $P_s$ is the reference power of the
obstruction-sensitive component and $P_b$
is the residual power, assumed approximately
invariant with respect to $Z$.

Normalizing by $P(0)=P_s+P_b$ gives the
structural power transmission factor
\begin{equation}
 T_{\rm blk}(Z)
 =\frac{P(Z)}{P(0)}
 =\frac{10^{-Z/10}+\eta}{1+\eta},
 \label{eq:ch5_block_transmission}
\end{equation}
where $\eta=P_b/P_s=10^{-L_{\rm diff}/10}$
denotes the residual-to-sensitive power ratio.

The corresponding obstruction loss is
\begin{equation}
\begin{aligned}
 L_{\rm blk}(Z)
 &=10\log_{10}\frac{1}{T_{\rm blk}(Z)}\\
 &=10\log_{10}
 \frac{1+\eta}{10^{-Z/10}+\eta}.
\end{aligned}
\label{eq:ch5_blk_phys}
\end{equation}

\subsubsection{Window accessibility loss}

For a given facade configuration, the share of illuminated
window area with an unobstructed path to the Rx varies with
receiver location. Let $T_{\rm clr}$ and $T_{\rm obs}$ denote
the effective power transmission coefficients of clear and
obstructed window connections, respectively, with
$0<T_{\rm obs}\leq T_{\rm clr}\leq1$. Under approximately
uniform illumination across the accessible windows $\mathcal V$
and incoherent power addition, the overall power
transmission factor is
\begin{equation}
\begin{aligned}
T_{\rm win}(\rho)
&=\frac{\sum_{w\in\mathcal V}A_wT_w}
{\sum_{v\in\mathcal V}A_v}\\
&=(1-\rho)T_{\rm obs}+\rho T_{\rm clr},
\end{aligned}
\label{eq:ch5_win_phys}
\end{equation}
where $T_w=T_{\rm clr}$ for $w\in\mathcal C$ and
$T_w=T_{\rm obs}$ otherwise. Because received power scales
with the illuminated opening area rather than the discrete
subdivision into individual window panes, the continuous
fraction $\rho$ directly governs window transmission and
reduces to $T_{\rm obs}$ whenever no clear window exists
($\mathcal C=\varnothing$, $\rho=0$). With
$T_j=10^{-L_j/10}$, $j\in\{\mathrm{obs},\mathrm{clr}\}$,
the corresponding window-accessibility loss is
\begin{equation}
L_{\rm win}(\rho)=10\log_{10}\frac{1}{T_{\rm win}(\rho)},
\label{eq:ch5_window_loss}
\end{equation}
which decreases smoothly from $L_{\rm obs}$ to $L_{\rm clr}$
as $\rho$ increases from zero to unity.

\setlength{\dbltextfloatsep}{9pt plus 1pt minus 2pt}
\begin{figure*}[!t]
\centering
\includegraphics[width=\textwidth]{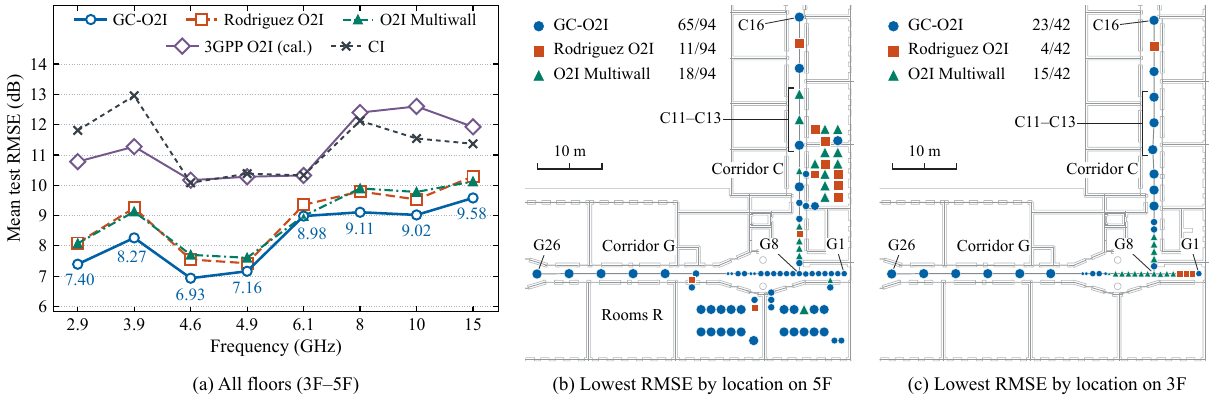}
\caption{Out-of-sample path-loss prediction. (a) Mean test RMSE at each frequency over 30 spatial splits across floors~3--5, with GC-O2I values in blue. (b) Lowest-RMSE model among the three geometry-aware candidates across the 94 fifth-floor locations. (c) Lowest-RMSE model across the 42 third-floor locations.}
\label{fig:ch5_band_rmse}
\end{figure*}
\subsection{Model Validation}
\label{subsec:ch5_evaluation}

\subsubsection{Overall and frequency-dependent prediction accuracy}
GC-O2I is benchmarked against the close-in (CI), calibrated 3GPP
O2I~\cite{3gpp38901}, Rodriguez O2I~\cite{rodriguez2017o2i}, and O2I
Multiwall models over 177 CAD-registered corridor and room positions
across floors~3--5 using 30 spatially stratified splits, each assigning
142 locations to training and 35 to testing while grouping observations
at the same horizontal coordinates. All five models are refitted on
each training split by frequency-balanced least squares; for GC-O2I,
the RT weights in~\eqref{eq:ch5_zrt} remain fixed while
$L_{\mathrm{obs}}$, $L_{\mathrm{clr}}$, $L_{\mathrm{diff}}$, and
$\Delta\gamma$ are fitted.

Per-band noise-floor screening (Section~\ref{sec:measurement}) is
applied only during evaluation. With $e_{m,i,s}=\widehat{PL}_{m,i,s}-PL_i$ on pair $i$
in the screened subset $\mathcal{T}_s(A)$, accuracy is reported as
\begin{equation}
 \overline{\mathrm{RMSE}}_m(A)=\frac{1}{30}\sum_{s=1}^{30}
 \sqrt{\frac{1}{|\mathcal{T}_s(A)|}
 \sum_{i\in\mathcal{T}_s(A)}e_{m,i,s}^2}.
 \label{eq:ch5_rmse}
\end{equation}

GC-O2I achieves a mean test RMSE of 8.29~dB, 26.1\% below calibrated
3GPP O2I (11.21~dB) and 0.61~dB below each multiwall benchmark
(8.90~dB), while CI yields 11.39~dB. It ranks lowest at all eight
frequencies [Fig.~\ref{fig:ch5_band_rmse}(a)], edging out O2I
Multiwall by 0.004~dB at 6.1~GHz and widening the margin over both
multiwall models to 0.51--0.79~dB at 8, 10, and 15~GHz.

\subsubsection{Spatial error decomposition}
To distinguish per-band offsets from spatial prediction errors, let
$\mathcal{T}_{s,f}$ denote the $n_{sf}=|\mathcal{T}_{s,f}|$ screened
test pairs at frequency $f$ in split $s$ with total count
$N_s=\sum_f n_{sf}$, and let $\bar{e}_{m,s,f}$ denote the mean test
error of model $m$ on $\mathcal{T}_{s,f}$. The test MSE decomposes
orthogonally as
\begin{equation}
\begin{aligned}
\mathrm{MSE}_{m,s}
&=B_{m,s}+S_{m,s},\\
B_{m,s}
&=\frac{1}{N_s}\sum_f n_{sf}\bar{e}_{m,s,f}^{\,2},\\
S_{m,s}
&=\frac{1}{N_s}\sum_f
\sum_{i\in\mathcal{T}_{s,f}}
(e_{m,i,s}-\bar{e}_{m,s,f})^2,
\end{aligned}
\label{eq:ch5_mse_decomposition}
\end{equation}
where $B_{m,s}$ is the mean squared band offset and $S_{m,s}$ is the
sample-weighted within-band spatial error variance. Centering is used
solely for this diagnostic, with spatial RMSE defined as the 30-split
mean of $\sqrt{S_{m,s}}$.

\begin{table}[!t]
\centering
\caption{Overall and Within-Band Spatial Error Decomposition of Calibrated Models}
\label{tab:ch5_spatial}
\footnotesize
\setlength{\tabcolsep}{1.7pt}
\renewcommand{\arraystretch}{1.07}
\begin{tabular*}{\columnwidth}{@{\extracolsep{\fill}}lrrrrr@{}}
\toprule
& \multicolumn{2}{c}{Mean RMSE (dB)}
& \multicolumn{2}{c}{$\Delta$MSE (dB$^2$)} & Spatial \\
\cmidrule(lr){2-3}\cmidrule(lr){4-5}
Model & Overall & Spatial & Total & Spatial & share (\%) \\
\midrule
\textbf{GC-O2I} & \textbf{8.292} & \textbf{7.754} & --- & --- & --- \\
Rodriguez O2I & 8.901 & 8.303 & 10.43 & 8.74 & 83.8 \\
O2I Multiwall & 8.901 & 8.374 & 10.44 & 9.90 & 94.8 \\
3GPP O2I (cal.) & 11.214 & 10.705 & 56.96 & 54.33 & 95.4 \\
CI & 11.389 & 10.644 & 60.85 & 53.02 & 87.1 \\
\bottomrule
\end{tabular*}
\par\vspace{2pt}
\begin{minipage}{\columnwidth}
\footnotesize
$\Delta$MSE is the mean MSE of each benchmark minus that of GC-O2I.
The spatial share is the spatial $\Delta$MSE divided by the total
$\Delta$MSE, computed before rounding.
\end{minipage}
\end{table}

As shown in Table~\ref{tab:ch5_spatial}, GC-O2I lowers spatial MSE
relative to Rodriguez O2I by 8.74~dB$^2$ (12.6\%), accounting for
83.8\% of the 10.43-dB$^2$ total MSE reduction. The spatial share rises
to 94.8\% against O2I Multiwall and 95.4\% against calibrated 3GPP O2I,
confirming that the gains come mainly from capturing within-band
spatial variation rather than adjusting band-level offsets.

\subsubsection{Location-specific prediction accuracy}
Across the three indoor zones, GC-O2I achieves mean RMSEs of 8.65,
8.35, and 7.43~dB in corridors~G and~C and rooms~R, respectively,
lowering mean RMSE by 0.88, 0.41, and 0.14~dB relative to the stronger
multiwall benchmark in each zone (Rodriguez O2I in corridors~G and~C,
and O2I Multiwall in rooms~R). At each location $q$, uncentered errors
give the point RMSE
\begin{equation}
 \mathrm{RMSE}_m(q)=\sqrt{\frac{1}{|\mathcal{F}_q|}
 \sum_{f\in\mathcal{F}_q}\frac{1}{|\mathcal{S}_{q,f}|}
 \sum_{s\in\mathcal{S}_{q,f}}e_{m,q,f,s}^2},
 \label{eq:ch5_point_rmse}
\end{equation}
where $\mathcal{F}_q$ contains the retained frequencies at $q$ and
$\mathcal{S}_{q,f}$ the test splits for $(q,f)$.

Among the three geometry-aware models in
Fig.~\ref{fig:ch5_band_rmse}(b) and~(c), GC-O2I ranks first at 65 of 94
fifth-floor locations (all 26 positions along corridor~G, 32 of 52
enclosed rooms~R, and 7 of 16 positions along turning corridor~C) and
23 of 42 third-floor locations. On the third floor, it leads at only
one of the first 15 less obstructed positions in corridor~G (G1--G15),
but wins at all 11 deeper positions G16--G26 and at 11 of 16 positions
beyond the turn along corridor~C. Overall, these spatial distributions
show that GC-O2I offers its clearest advantage under complex,
multi-obstacle indoor propagation conditions.

\subsection{Component Ablation Analysis}
\label{subsec:ch5_ablation}
To isolate the contribution of each modeling component,
Table~\ref{tab:ch5_ablation} refits five ablated variants under the
same 30-split noise-screened protocol. Removing all geometric terms
increases mean test RMSE by 2.93~dB to 11.23~dB, confirming that
building structure drives most of the accuracy gain. Omitting the
shared excess frequency term raises RMSE by 0.60~dB, whereas assigning
separate frequency exponents to clear- and obstructed-window locations
improves RMSE by only 0.007~dB to 8.285~dB, justifying a single shared
$\Delta\gamma$ for wideband mean prediction while treating local
frequency nonmonotonicity as residual error. Removing window
accessibility or structural obstruction increases RMSE by 0.55 and
0.50~dB, respectively, and replacing the saturating obstruction term
with linear attenuation degrades RMSE by 0.39~dB, confirming the
benefit of the incoherent power-superposition formulation.

\begin{table}[!t]
\centering
\caption{Component Ablation Results for the Proposed GC-O2I Model}
\label{tab:ch5_ablation}
\fontsize{7.5}{9}\selectfont
\setlength{\tabcolsep}{4.5pt}
\renewcommand{\arraystretch}{1.14}
\begin{tabular}{@{}lrr@{}}
\toprule
Model variant & Mean RMSE (dB) & $\Delta\mathrm{RMSE}$ (dB) \\
\midrule
\textbf{Full GC-O2I} & \textbf{8.29} & \textbf{---} \\
Without all geometry terms & 11.23 & $+2.93$ \\
Without excess frequency term ($\Delta\gamma=0$) & 8.90 & $+0.60$ \\
Constant window loss & 8.85 & $+0.55$ \\
Without obstruction loss ($L_{\mathrm{blk}}=0$) & 8.80 & $+0.50$ \\
Linear instead of saturating $L_{\mathrm{blk}}$ & 8.68 & $+0.39$ \\
\bottomrule
\end{tabular}
\end{table}

Evaluating the four geometric inputs individually, omitting
$\rho$, $N_c$, $N_p$, or $\ell_{\mathrm{eff}}$ raises mean test
RMSE by 0.55, 0.29, 0.10, and 0.03~dB, respectively, confirming
that each retained input contributes positively to prediction
accuracy.

\section{Conclusion}
\label{sec:conclusion}
This paper investigated upper mid-band outdoor-to-indoor (O2I)
coverage characterization and path-loss prediction from 2.9 to 15~GHz
in the context of 5G-to-6G macro-site reuse. Across 226 indoor
positions under a common 10-Mb/s uplink budget, coverage dropped from
93.4\% at 4.9~GHz to 64.2\% at 8~GHz and 35.0\% at 15~GHz, requiring an
additional 5.89--10.78~dB of link margin across 6.1--15~GHz to sustain
90\% coverage. Equally important, severe spatial disparities emerged at
the same frequency: at 8~GHz, coverage reached 94.9\% along a straight
corridor versus 35.9\% in turning corridors and stairwells; at 6.1~GHz,
the turning route was 0.91~m shorter than the straight route yet
incurred 26.25~dB higher excess path loss. Such layout-driven
variations exceed what conventional distance- and entry-based O2I
models can resolve.

To identify the building structures driving these spatial differences,
we developed an SPVIM-based screening framework using ray-tracing data
from 36 synthetic buildings to evaluate 40 CAD-derived geometric
descriptors, isolating five dominant descriptors governed by indoor
structural obstruction and clear-window accessibility. Built on these
descriptors, the proposed GC-O2I model achieved a mean test RMSE of
8.29~dB over 30 spatial splits of 177 measured positions, reducing RMSE
by 26.1\% relative to calibrated 3GPP O2I and by 0.61~dB relative to
both multiwall benchmarks. Its advantage was most pronounced under
heavy obstruction, ranking first among the geometry-aware models at 65
of 94 fifth-floor and 23 of 42 third-floor locations, including all 11
deep corridor positions and 11 of 16 post-turn positions on the third
floor. These results demonstrate that incorporating readily available
floor-plan geometry improves upper mid-band O2I spatial prediction and
helps operators pinpoint coverage gaps behind turns and partitions;
validating transferability across buildings with diverse facade
materials and layouts remains an important direction for future work.

\end{document}